\documentclass[11pt,a4paper]{article}
\usepackage[
  a4paper,
  top=28mm,
  bottom=28mm,
  left=27mm,
  right=27mm
]{geometry}

\usepackage[T1]{fontenc}
\usepackage{newtxtext}

\usepackage{mathtools}
\usepackage{amsthm}
\usepackage{newtxmath}
\usepackage{bm}
\usepackage{dsfont}
\usepackage{upgreek}
\usepackage{microtype}

\numberwithin{equation}{section}
\allowdisplaybreaks[1]

\providecommand{\mathbbm}[1]{\mathds{#1}}

\usepackage{graphicx}
\usepackage{booktabs}
\usepackage{array}
\usepackage{tabularx}
\usepackage{threeparttable}
\usepackage{caption}
\usepackage{subcaption}
\usepackage{placeins}

\usepackage{algorithm}
\usepackage{algpseudocode}
\usepackage{listings}
\usepackage{enumitem}
\usepackage{csquotes}

\setlist[itemize]{
  leftmargin=*,
  topsep=0.4em,
  itemsep=0.2em,
  parsep=0pt
}

\setlist[enumerate]{
  leftmargin=*,
  topsep=0.4em,
  itemsep=0.2em,
  parsep=0pt
}

\usepackage{xcolor}
\usepackage{tikz}

\definecolor{journalblue}{HTML}{24527A}
\definecolor{codegray}{HTML}{444444}

\usepackage{titlesec}

\titleformat{\section}[block]
  {\normalfont\large\bfseries}
  {\thesection}{0.7em}{}

\titleformat{\subsection}[block]
  {\normalfont\normalsize\bfseries}
  {\thesubsection}{0.7em}{}

\titleformat{\subsubsection}[block]
  {\normalfont\normalsize\itshape}
  {\thesubsubsection}{0.7em}{}

\titlespacing*{\section}
  {0pt}
  {2.8ex plus 0.8ex minus 0.2ex}
  {1.1ex plus 0.2ex}

\titlespacing*{\subsection}
  {0pt}
  {2.2ex plus 0.6ex minus 0.2ex}
  {0.8ex plus 0.2ex}

\titlespacing*{\subsubsection}
  {0pt}
  {1.7ex plus 0.5ex minus 0.2ex}
  {0.6ex plus 0.1ex}

\usepackage[authoryear,round]{natbib}

\setcitestyle{
  aysep={,},
  citesep={;}
}

\usepackage{xurl}
\usepackage{hyperref}

\hypersetup{
  colorlinks=true,
  linkcolor=black,
  citecolor=black,
  urlcolor=journalblue,
  bookmarksnumbered=true,
  bookmarksopen=false,
  pdfborder={0 0 0}
}

\usepackage[nameinlink,noabbrev]{cleveref}

\crefname{figure}{Figure}{Figures}
\Crefname{figure}{Figure}{Figures}

\crefname{subfigure}{Figure}{Figures}
\Crefname{subfigure}{Figure}{Figures}

\crefname{table}{Table}{Tables}
\Crefname{table}{Table}{Tables}

\crefname{equation}{Equation}{Equations}
\Crefname{equation}{Equation}{Equations}

\crefname{section}{Section}{Sections}
\Crefname{section}{Section}{Sections}

\crefname{subsection}{Section}{Sections}
\Crefname{subsection}{Section}{Sections}

\crefname{subsubsection}{Section}{Sections}
\Crefname{subsubsection}{Section}{Sections}

\crefname{appendix}{Appendix}{Appendices}
\Crefname{appendix}{Appendix}{Appendices}

\crefname{algorithm}{Algorithm}{Algorithms}
\Crefname{algorithm}{Algorithm}{Algorithms}

\theoremstyle{plain}

\theoremstyle{definition}

\theoremstyle{remark}

\theoremstyle{definition}

\crefname{theorem}{Theorem}{Theorems}
\Crefname{theorem}{Theorem}{Theorems}

\crefname{proposition}{Proposition}{Propositions}
\Crefname{proposition}{Proposition}{Propositions}

\crefname{definition}{Definition}{Definitions}
\Crefname{definition}{Definition}{Definitions}

\crefname{example}{Example}{Examples}
\Crefname{example}{Example}{Examples}

\crefname{remark}{Remark}{Remarks}
\Crefname{remark}{Remark}{Remarks}

\crefname{task}{Task}{Tasks}
\Crefname{task}{Task}{Tasks}

\newsavebox{\pdpanelbox}
\newlength{\pdpanelwidth}
\newlength{\pdtrimleft}
\newlength{\pdtrimright}

\newcommand{\pdimagepanel}[4]{%
  \begingroup
  \sbox{\pdpanelbox}{\includegraphics{#2}}%
  \setlength{\pdpanelwidth}{\wd\pdpanelbox}%
  \setlength{\pdtrimleft}{#3\pdpanelwidth}%
  \setlength{\pdtrimright}{#4\pdpanelwidth}%
  \edef\pdshowimage{%
    \noexpand\includegraphics[
      width=#1,
      trim={\the\pdtrimleft\space 0pt\space
            \the\pdtrimright\space 0pt},
      clip
    ]{#2}%
  }%
  \pdshowimage
  \endgroup
}

\title{Evaluating the Added Value of Response Times in\\ Probability Discounting}

\author{
Binheng Zheng\\
\normalsize Heidelberg University\\
\normalsize
\href{mailto:binheng.zheng@stud.uni-heidelberg.de}
{binheng.zheng@stud.uni-heidelberg.de}
}

\date{}

\begin{document}

\maketitle

\begin{abstract}
Response times (RTs) may constrain subjective valuation beyond choices
alone, but their contribution to probability-discounting models remains
uncertain. To examine this contribution, we compared three descriptive
joint choice--RT models with a choice-only baseline using reward and
loss data from 49 participants across two runs. The models shared
hyperbolic valuation and logistic choice, while the RT components used
absolute value difference, squared value difference, or mean absolute
subjective value. Simulated recovery was evaluated alongside across-run
agreement and prediction of the second run from first-run estimates
without refitting. In simulations, joint estimation reduced normalized
root mean squared error for log discounting rates by $0.003$--$0.016$.
Despite these modest gains, empirical comparisons showed no clear
improvement in parameter agreement or held-out choice prediction.
Absolute-agreement intraclass correlations were $0.645$--$0.685$ for
log reward discounting and $0.157$--$0.181$ for log loss discounting.
Model recovery was also limited, with the generating RT mapping
correctly identified in 32.5\%--53.0\% of simulations; empirical
comparisons did not establish a preferred mapping. Under the substantial
stimulus-range shift between runs, extreme predictions strongly
influenced held-out scores, particularly for the squared-difference
mapping. Stress simulations revealed extrapolation errors even when
the fitted mapping matched the generating model.
\end{abstract}

\section{Introduction}

Probability discounting describes how outcome probability affects
subjective valuation. Valuation parameters are typically inferred from
participants' choices between a certain outcome and a probabilistic
alternative
\citep{rachlin1991subjective,green2004}.
Experimental work on gains and losses also shows that outcome magnitude
can influence probability discounting differently across outcome signs
\citep{estle2006amount}.

Incorporating response times (RTs) may place additional constraints on
these choice-based estimates. Sequential-sampling models illustrate how
the two observations can jointly inform accounts of decision formation
\citep{ratcliff2008diffusion}. Work on joint estimation has examined
both parameter recovery \citep{ballard2019joint} and out-of-sample choice
prediction through a decision-process model
\citep{clithero2018prediction}.
More recently, incorporating RT into Gaussian-process models improved
latent-value estimation and held-out choice prediction on empirical
preference and perception datasets \citep{shvartsman2024rt}.

Recovery tests an estimator under known generating assumptions
\citep{wilson2019ten}, leaving empirical stability and prediction after
stimulus change to be evaluated separately. Experimental work further shows that
robust task effects need not yield reliable measures of individual
differences \citep{hedge2018reliability}. We therefore distinguished recovery of known generating
parameters from agreement between empirical estimates across runs
and prediction of held-out observations.

We evaluated these criteria using three descriptive joint choice--RT
models fitted by maximum a posteriori (MAP) estimation. Each model
combined a hyperbolic valuation function with separate reward and loss
discounting rates and a logistic choice rule. Within this common
framework, the RT predictors were absolute subjective-value difference,
squared value difference, or mean absolute subjective value. These
descriptive associations did not represent within-trial evidence
accumulation, decision boundaries, or non-decision time. Comparisons
with a choice-only baseline assessed recovery, across-run agreement,
and held-out choice prediction. To evaluate transfer under the observed
stimulus change, we predicted Run B from Run-A estimates without
refitting and compared RT predictions among the joint models.

\section{Methods}

\subsection{Dataset and preprocessing}

We analyzed paired probability-discounting runs from 49 participants.
On each trial, participants chose between a certain monetary outcome
and a probabilistic alternative in a reward or loss condition.
Each run contained 200 trials per participant, split into 100 reward
and 100 loss trials. Within each condition, 20 trials were scheduled at
each of five outcome probabilities $p$: $0.10$, $0.25$, $0.50$, $0.75$,
and $0.90$. The certain and uncertain amounts, $r_{\mathrm{cert}}$ and
$r_{\mathrm{uncert}}$, retained their original signs: positive for
rewards and negative for losses.

Primary estimates from Run A were used to predict the held-out Run-B
data. To assess parameter agreement separately, we also fitted Run B
independently; these fits were not used to recalibrate predictions.

Valid choices were recoded from source codes 1 (certain) and 2
(uncertain) to $y=0$ and $y=1$, respectively. Missing responses, coded
0 in the source files, were excluded from both likelihood components.
For trials with valid choices, we converted RTs from
milliseconds to seconds and retained finite, positive values without
additional trimming in the primary analysis.

Source probabilities were converted from percentages to proportions
before odds against the outcome were recomputed and checked against
the supplied odds column. The auxiliary experimental-condition field
\texttt{p\_cert}, which was unavailable in Run A, was not used as a
predictor.

Excluding the 68 trials with missing choices from 19,600 recorded
trials left 19,532 observations with both a valid choice and a valid RT
(Table~\ref{tab:data_summary}). Missing choices affected 25 participants,
with no participant contributing more than eight such trials.
We did not model missingness. Among retained observations, RTs ranged
from approximately $0.20$ to $10.00$~s.

The stimulus ranges differed substantially between runs.
The largest absolute uncertain amount was 4,550 in Run A, compared with
797,366.84 for reward trials and 16,287.97 for loss trials in Run B,
expressed in the dataset's monetary units.

\begin{table}[htbp]
\centering
\small
\caption{Behavioral summaries by run and condition.}
\label{tab:data_summary}

\begin{threeparttable}

\begin{tabular*}{\textwidth}
{@{\extracolsep{\fill}}llrrr@{}}
\toprule
Run & Condition & Retained trials & Uncertain choice & Median RT [IQR], s \\
\midrule
A & Reward & 4,889 & 0.402 & 2.007 [1.454, 2.873] \\
A & Loss   & 4,860 & 0.386 & 2.391 [1.694, 3.470] \\
B & Reward & 4,894 & 0.526 & 1.642 [1.137, 2.302] \\
B & Loss   & 4,889 & 0.480 & 1.796 [1.193, 2.595] \\
\bottomrule
\end{tabular*}

\begin{tablenotes}[flushleft]
\footnotesize
\item \textit{Note.}
Behavioral summaries pool retained trials within each run and condition.
Uncertain-choice values are proportions. RT denotes response time;
IQR denotes interquartile range.
\end{tablenotes}
\end{threeparttable}
\end{table}

\subsection{Model specification}

Although the three joint models shared their valuation and choice
likelihoods, they used different RT predictors with correspondingly
scaled slope priors.
M2 also used different slope bounds, so comparisons concerned the
complete predictor, prior, and bound specifications. We fitted each
model independently, allowing parameters with the same interpretation
to take different estimated values across models. In the notation
below, model subscripts are suppressed where a parameter's functional
role is common across models.

\subsubsection{Valuation and choice}

For trial $i$ from participant $j$, odds against the uncertain outcome
were
\begin{equation}
O_{ij}=\frac{1-p_{ij}}{p_{ij}}.
\end{equation}

We adopted a hyperbolic probability-discounting function
\citep{green2004}. Monetary amounts were divided by the fixed scale
$s_0=10$, retaining their signs:
\begin{equation}
\begin{aligned}
V_{\mathrm{cert},ij}
&=\frac{r_{\mathrm{cert},ij}}{s_0},\\
V_{\mathrm{uncert},ij}
&=\frac{r_{\mathrm{uncert},ij}/s_0}
        {1+k_{j,c_{ij}}O_{ij}},
\end{aligned}
\label{eq:valuation}
\end{equation}
where $c_{ij}\in\{R,L\}$ denotes reward or loss condition and
$k_{j,R},k_{j,L}>0$ are participant-specific discounting rates.

Reward--loss differences in discounting rates are specific to this
valuation model and should not be interpreted as model-free measures
of risk preference. At fixed positive odds against the outcome, larger
$k$ attenuates outcome magnitude more strongly: subjective value
decreases for rewards and becomes less negative for signed losses.

The value difference was
\begin{equation}
\Delta V_{ij}
=
V_{\mathrm{uncert},ij}-V_{\mathrm{cert},ij}.
\end{equation}
Positive values therefore favor the uncertain option in either
condition.

We used a logistic choice rule within the stochastic-choice framework
\citep{luce1959}:
\begin{equation}
\begin{aligned}
\pi_{ij}
&=
\operatorname{logit}^{-1}
\left(\beta_j\Delta V_{ij}\right),\\
y_{ij}
&\sim \operatorname{Bernoulli}(\pi_{ij}),
\end{aligned}
\label{eq:choice}
\end{equation}
where $\beta_j>0$ controls choice sensitivity. We used a single
$\beta_j$ across reward and loss conditions and included neither a
choice intercept nor a lapse component.

\subsubsection{Response-time mappings}

All joint models assumed a lognormal RT distribution:
\begin{equation}
\log T_{ij}
\sim
\mathcal{N}\left(\mu_{ijm},\sigma_j^2\right),
\label{eq:rt_distribution}
\end{equation}
with
\begin{equation}
\mu_{ijm}
=
\alpha_j
+
\delta_{j,L}\mathbbm{1}(c_{ij}=L)
-
b_{j,m}g_{m,ij}.
\label{eq:rt_location}
\end{equation}

Because the predictor enters with a negative sign and $b_{j,m}$ is
constrained to be positive, all three models impose shorter predicted
RTs at larger predictor values. The intercept $\alpha_j$ is expected
log RT in the reward condition at a predictor value of zero, while
$\delta_{j,L}$ gives the additive loss-condition shift. Residual
standard deviation on the log-RT scale is denoted by $\sigma_j>0$.
Within a participant, this residual standard deviation and the slope
$b_{j,m}>0$ were shared across conditions.

The competing predictors were
\begin{equation}
\begin{aligned}
g_{1,ij}
&=\left|\Delta V_{ij}\right|,\\
g_{2,ij}
&=\left(\Delta V_{ij}\right)^2,\\
g_{3,ij}
&=
\frac{
\left|V_{\mathrm{cert},ij}\right|
+
\left|V_{\mathrm{uncert},ij}\right|
}{2}.
\end{aligned}
\label{eq:rt_predictors}
\end{equation}

The absolute-difference model, M1, assumes a linear decrease in expected log RT
with greater value separation. The direction of this descriptive
association is qualitatively consistent with value-comparison accounts
\citep{krajbich2010visual}. M2 retains value separation as the predictor
but introduces quadratic curvature. The exploratory magnitude model,
M3, instead links RT to the overall subjective magnitude of the options.
Research on reward and response vigor offers indirect motivation for
examining magnitude \citep{niv2007tonic,shadmehr2016}, without deriving
this mapping or its extension to losses.

\subsubsection{Joint likelihood and choice-only baseline}

Let $\boldsymbol{x}_{ij}$ denote the observed trial characteristics,
including amounts, probability, and condition.
The joint models assumed conditional independence between choice and RT:
\begin{equation}
\begin{aligned}
&p(y_{ij},T_{ij}\mid\boldsymbol{x}_{ij},\theta_{j,m})\\
&\qquad =
p(y_{ij}\mid\boldsymbol{x}_{ij},\theta_{j,m})
p(T_{ij}\mid\boldsymbol{x}_{ij},\theta_{j,m}).
\end{aligned}
\label{eq:joint}
\end{equation}

Choice and RT were coupled through their shared valuation parameters.
After conditioning on stimuli and parameters, however, the model did
not represent residual trial-level dependence between the two outcomes.
We also treated included trials as conditionally independent given
their observed stimuli and participant-level parameters, summing their
likelihood contributions without additional weighting between modalities.

The choice-only baseline omitted the RT likelihood while retaining
the same valuation function, logistic choice rule, valid-choice
observations, and priors and bounds on the shared parameters.
Because the joint and choice-only likelihoods score different observed
quantities, they were not compared directly.

\subsection{Parameter estimation}

Boundary accumulation in initial Run-A maximum-likelihood fits
prompted us to use bounded maximum a posteriori (MAP) estimation for
all final model comparisons. Parameters were estimated separately for
each participant.

The optimized parameter vector for a joint model was
\begin{equation}
\theta_{j,m}
=
\left(
\log k_{j,R},
\log k_{j,L},
\log\beta_j,
\alpha_j,
\delta_{j,L},
\log b_{j,m},
\log\sigma_j
\right).
\label{eq:parameter_vector}
\end{equation}
The choice-only vector contained its first three components.
Positive parameters were obtained by exponentiating their fitting
coordinates.

Run-A estimates maximized
\begin{equation}
\widehat{\theta}_{j,m}
=
\operatorname*{arg\,max}_{\theta_{j,m}\in\Theta_m}
\left\{
\log p(D_{j,A}\mid\theta_{j,m})
+
\log p(\theta_{j,m})
\right\},
\label{eq:map}
\end{equation}
where $\Theta_m$ is the bounded parameter domain.
Independent regularizing Gaussian priors were specified on the
coordinates in Equation~\ref{eq:parameter_vector}, with optimization
restricted to the ranges in Table~\ref{tab:priors}.

To scale the prior for $\log b_{j,m}$ to its RT predictor, we calculated
$g_{95,m}$ as the 95th percentile of $g_m$ pooled across finite Run-A
trials. Predictors were evaluated at the fixed reference values
$k_R=k_L=1$, without using participant-specific fitted values or Run-B
outcomes. We then specified
$\log b_{j,m}\sim\mathcal{N}(-\log g_{95,m},1.5^2)$, which implies a
prior median for $b_{j,m}$ of $1/g_{95,m}$ before restriction to the
optimization domain.

L-BFGS-B optimization used 20 reproducible starting points, beginning
at the midpoint of the bounds. The remaining 19 starts were sampled
uniformly within the bounds using deterministic seeds. We allowed a
maximum of 5,000 iterations and set $\texttt{ftol}=10^{-10}$ and
$\texttt{gtol}=10^{-6}$, retaining the solution with the highest
log-posterior objective among valid starts.

Run-A and recovery fits required optimizer success and finite
objective, parameter, and gradient values.
Independent Run-B reliability fits additionally required a
projected-gradient infinity norm no greater than $10^{-3}$.
This additional validity criterion was not applied retrospectively to
Run-A or recovery fits.

\begin{table}[tbp]
\centering
\small
\caption{Priors and optimization ranges.}
\label{tab:priors}

\begin{threeparttable}

\begin{tabularx}{\textwidth}{@{}lXl@{}}
\toprule
Fitting coordinate & Gaussian prior & Optimization range \\
\midrule
$\log k_{j,R}$
& $\mathcal{N}(0,2^2)$
& $[-4.605,4.605]$ \\

$\log k_{j,L}$
& $\mathcal{N}(0,2^2)$
& $[-4.605,4.605]$ \\

$\log\beta_j$
& $\mathcal{N}(0,2^2)$
& $[-4.605,4.605]$ \\

$\alpha_j$
& $\mathcal{N}(\log 2,1^2)$
& $[-3,3]$ \\

$\delta_{j,L}$
& $\mathcal{N}(0,1^2)$
& $[-2,2]$ \\

$\log\sigma_j$
& $\mathcal{N}(\log 0.5,0.75^2)$
& $[-2.996,0.693]$ \\

$\log b_{j,m}$
& $\mathcal{N}(-\log g_{95,m},1.5^2)$
& \shortstack[l]{
$[-9.210,4.605]$ for M1 and M3\\
$[-11.513,2.303]$ for M2
} \\
\bottomrule
\end{tabularx}

\begin{tablenotes}[flushleft]
\footnotesize
\item \textit{Note.}
Priors apply to the displayed fitting coordinates within the
optimization domains. The same priors and bounds were used for shared
parameters in the joint and choice-only models.
The predictor reference percentiles were
$g_{95,1}=11.363$, $g_{95,2}=129.352$, and $g_{95,3}=9.530$.
Ranges and reference percentiles are rounded here;
the implementation retains their configured precision.
\end{tablenotes}
\end{threeparttable}
\end{table}

\subsection{Model evaluation}

\subsubsection{Parameter and model recovery}

For each generating RT model, we simulated 200 synthetic participants
using the model-specific Run-A MAP estimates and observed stimulus
designs of the 49 source participants. Each replicate represented one
synthetic participant with paired Run-A and Run-B datasets from one
source participant, so each source was reused four or five times per
generating model. Although the simulations retained the stimulus
sequences, they generated choices and RTs on every trial without
reproducing empirical missingness.

After fitting all three joint models and the choice-only baseline to
synthetic Run A, we compared the correctly specified joint model with
the baseline for parameter recovery. Evaluation used the fitting
coordinates in Equation~\ref{eq:parameter_vector}, placing positive
parameters on their log scales. We calculated Pearson correlations
between generating and recovered parameters, root mean squared error
(RMSE), normalized RMSE (NRMSE), and ordinary least squares calibration
slopes. NRMSE was calculated by dividing RMSE by the corresponding range of
generating values across the 200 nominal replicates. Calibration slopes
were obtained by regressing recovered values on generating values.

Recovery was conditional on the observed designs and empirical
distribution of fitted generating parameters and did not cover the
entire admissible parameter space. The generating parameters were
treated as known, so recovery did not establish their validity as
representations of participants' latent valuation. Within this setting,
model recovery selected the mapping with the highest synthetic Run-B
RT mean log predictive density (MLPD).

We examined extrapolation under extreme stimulus designs in a separate
set of stress simulations, reported as descriptive prediction
diagnostics. These were excluded from the nominal parameter-recovery
metrics and model-selection proportions. The additional 50 replicates
per generating model reused the six source participants with the
largest absolute uncertain amounts across both runs, with each source
design appearing eight or nine times.

Recovery intervals are descriptive Monte Carlo summaries conditional
on the selected generating parameters and designs. The bootstrap resampled
synthetic replicates without incorporating uncertainty in the
source-participant parameter estimates or resampling source
participants as clusters.

\subsubsection{Across-run parameter agreement}

Using independent fits to Runs A and B, we quantified absolute
agreement with ICC(A,1), the single-measure absolute-agreement
intraclass correlation coefficient \citep{mcgraw1996icc}, and rank
consistency with Spearman correlations. These statistics measure agreement under the observed
stimulus-distribution change and do not isolate trait stability from
differences in measurement information or estimation behavior. As in the recovery
analysis, we used the fitting coordinates in
Equation~\ref{eq:parameter_vector}, evaluating positive parameters on
their log scales. The effect of including RT was summarized by
\begin{equation}
\Delta\mathrm{ICC}
=
\mathrm{ICC}_{\mathrm{joint}}
-
\mathrm{ICC}_{\text{choice-only}}.
\end{equation}

Each contrast used participants with valid estimates for both models
in both runs. Consequently, the choice-only ICC entering an M1 contrast
was recomputed on the M1-matched sample.
Intervals for $\Delta\mathrm{ICC}$ used 10,000 paired-participant
bootstrap resamples.

\subsubsection{Held-out prediction and statistical comparisons}

We applied Run-A MAP estimates to Run B without refitting and scored
choice prediction using Bernoulli MLPD, reporting accuracy
descriptively. For RT prediction, we evaluated the lognormal density
on the seconds scale:
\begin{equation}
\begin{aligned}
\log p(T_{ij}\mid\theta_{j,m},\boldsymbol{x}_{ij})
={}&-\log T_{ij}-\log\sigma_j-\frac{1}{2}\log(2\pi)\\
&-\frac{
\left(\log T_{ij}-\mu_{ijm}\right)^2
}{2\sigma_j^2}.
\end{aligned}
\label{eq:rt_score}
\end{equation}
The $-\log T_{ij}$ term is the lognormal Jacobian.
Predictive scores were evaluated at the MAP estimates and did not
integrate over parameter uncertainty.

We first averaged trial scores within each participant, condition,
and model, then calculated group summaries with equal weight for each
participant. Using MLPD, for which larger values indicate better
prediction, we compared each joint model with the choice-only baseline
on choices and compared M1--M3 pairwise on RT.

For each predictive contrast, 10,000 paired-participant bootstrap
resamples yielded unadjusted 95\% percentile intervals. Two-sided
tests used the centered bootstrap distribution. For participant-level
score differences $d_j$, observed mean $\bar d$, and bootstrap means
$\bar d_b^*$, the implemented test was
\begin{equation}
p_{\mathrm{boot}}
=
\frac{
1+\sum_{b=1}^{B}
\mathbbm{1}
\left(
\left|\bar d_b^*-\bar d\right|
\geq
\left|\bar d\right|
\right)
}{
B+1
},
\qquad B=10{,}000.
\end{equation}

For highly skewed score differences, the percentile intervals and
centered-bootstrap tests require careful interpretation because they
were computed separately and are not inversions of one another.
Holm correction \citep{holm1979} was applied separately to two families: the six
pairwise RT-model contrasts across two conditions and the six
joint-versus-choice-only contrasts across two conditions.

\subsubsection{Predictor-range and influence diagnostics}

The primary predictive comparisons retained all observations.
To characterize extrapolation, we defined fitted-predictor support
for each participant and model as the minimum-to-maximum range of
$g_m$ across pooled Run-A reward and loss trials. Run-B predictors were
then evaluated with the same Run-A estimates and flagged when they
fell outside this range.

Flagged trial proportions were summarized separately by condition,
whereas the affected-participant proportion counted anyone with at
least one flagged trial in either condition. We also calculated
within-range summaries and summaries excluding the worst-scoring
participant as descriptive diagnostics. Because fitted-predictor ranges
and corresponding trial subsets differed across models, the
within-range summaries did not provide matched comparisons on a common
evaluation set.

\FloatBarrier
\section{Results}

\subsection{Run-A estimates and contribution of the value term}

Across the joint models, median reward discounting rates ranged from
$k_R=3.9$ to $4.5$, compared with $k_L=1.0$ to $1.2$ for losses.
Under the adopted valuation function, this difference implies stronger
proportional attenuation of reward than loss magnitudes at matched odds
against the outcome. More than 85\% of participants had $k_R>k_L$.

Participant-median loss-condition RT shifts ranged from $0.181$ to
$0.190$ log units across models. Variation in the value-dependent term
was smaller than residual variation: its participant-median standard
deviation across retained Run-A trials was $0.034$ to $0.047$ log units,
compared with $0.413$ to $0.415$ for the residual standard deviation.
To compare these two sources of variation, we calculated
$q_{j,m}=s_{j,m}^2/(s_{j,m}^2+\sigma_j^2)$ for each participant and model,
where $s_{j,m}^2$ is the sample variance of $b_{j,m}g_{m,ij}$ across
retained Run-A trials. This ratio omits the condition shift and its
covariance with the value term, so it is not an overall RT coefficient
of determination. Participant-median values of $q_{j,m}$ ranged from
0.76\% to 1.46\% across models.

Although all 49 Run-A fits met the analysis acceptance criteria for
each model, one fit per model had at least one parameter within 1\% of
its optimization range boundary (Table~\ref{tab:fit_robustness}).

\subsection{Parameter and model recovery}

Under the nominal generating conditions, correctly specified joint
models yielded recovery correlations of
$0.940$--$0.945$ for $\log k_R$,
$0.947$--$0.949$ for $\log k_L$, and
$0.973$--$0.975$ for $\log\beta$. Corresponding NRMSEs ranged from
$0.039$ to $0.082$.

\begin{figure}[htbp]
\centering
\includegraphics[width=\linewidth]{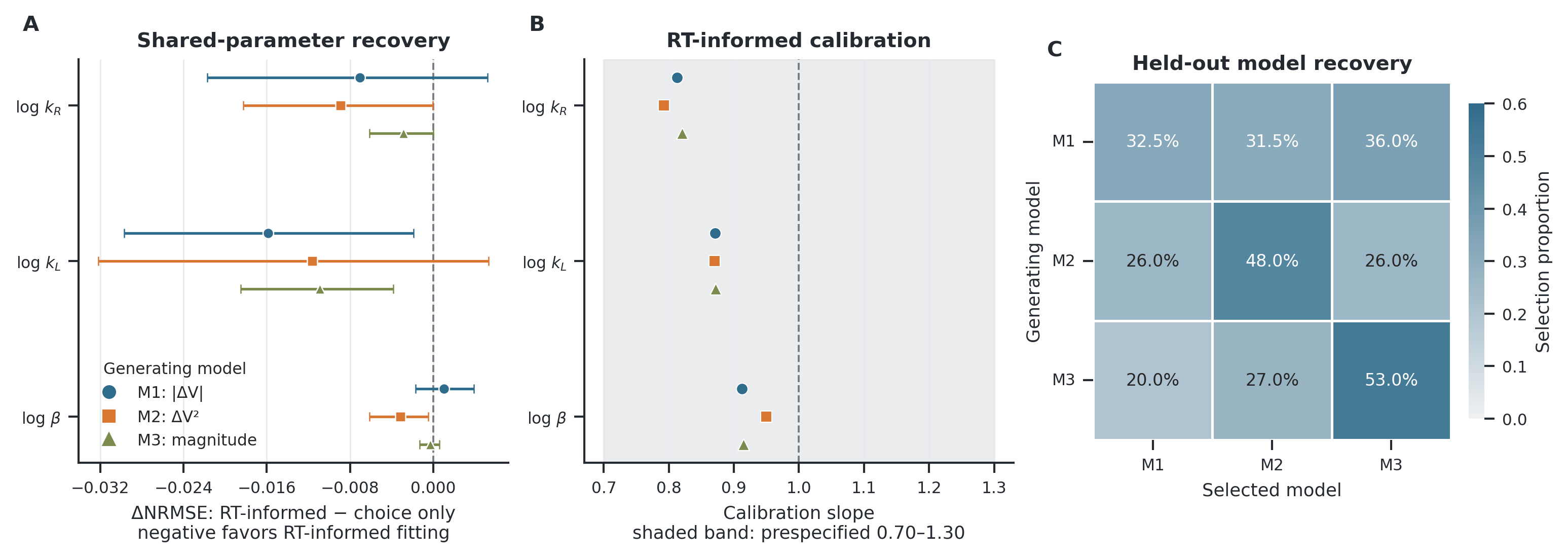}

\caption{
Parameter recovery and discrimination among RT mappings.
(A) Difference in shared-parameter NRMSE between each correctly
specified joint model and the choice-only baseline.
Negative values favor joint estimation.
Bars show unadjusted 95\% percentile intervals from resampling
200 nominal synthetic participants per generating model.
The intervals are conditional on the selected source parameters and
designs and do not incorporate source-participant sampling uncertainty.
(B) OLS calibration slopes of recovered on generating parameters.
The dashed line indicates a slope of 1;
the shaded region marks the 0.70--1.30 diagnostic range used in
the analysis configuration.
(C) Model-selection proportions based on synthetic Run-B RT MLPD.
Rows identify generating models and columns identify selected models.
}
\label{fig:recovery}
\end{figure}

Relative to choice-only estimation, joint estimation reduced NRMSE
in eight of nine model--parameter comparisons
(Figure~\ref{fig:recovery}A). The reductions for discounting rates were
$0.003$--$0.009$ for $\log k_R$ and $0.011$--$0.016$ for $\log k_L$.
Changes for $\log\beta$ were smaller: M2 and M3 improved by approximately
$0.003$ and less than $0.001$, respectively, while M1 worsened by
approximately $0.001$. Five descriptive percentile intervals excluded
zero.

Slopes below one indicate attenuation in the relationship between
recovered and generating values, which is compatible with shrinkage.
For the shared parameters, calibration slopes ranged from $0.792$ to
$0.949$ (Figure~\ref{fig:recovery}B).

Recovery correlations exceeded $0.94$ for $\alpha$, $\delta_L$, and
$\log\sigma$. The RT slope was recovered less accurately, with
correlations for $\log b$ of $0.845$ for M1, $0.900$ for M2, and $0.731$
for M3. Its recovery also showed positive mean bias on the log scale
($0.362$--$0.590$, recovered minus generating values) and calibration
slopes below one ($0.711$--$0.841$).

The complete Run-A fitting and Run-B prediction procedure showed
limited discrimination among generating RT mappings
(Figure~\ref{fig:recovery}C). Its selection rates reflect mapping
discrimination together with parameter-estimation error and
extrapolation under the observed designs. Uniform random selection
among three models would identify the generating mapping with
probability $1/3$, providing a descriptive reference. The generating
model was selected in 65 of 200 M1 simulations (32.5\%),
96 of 200 M2 simulations (48.0\%), and
106 of 200 M3 simulations (53.0\%).

\subsection{Across-run parameter agreement}

\begin{figure}[tbp]
\centering
\includegraphics[width=\linewidth]
{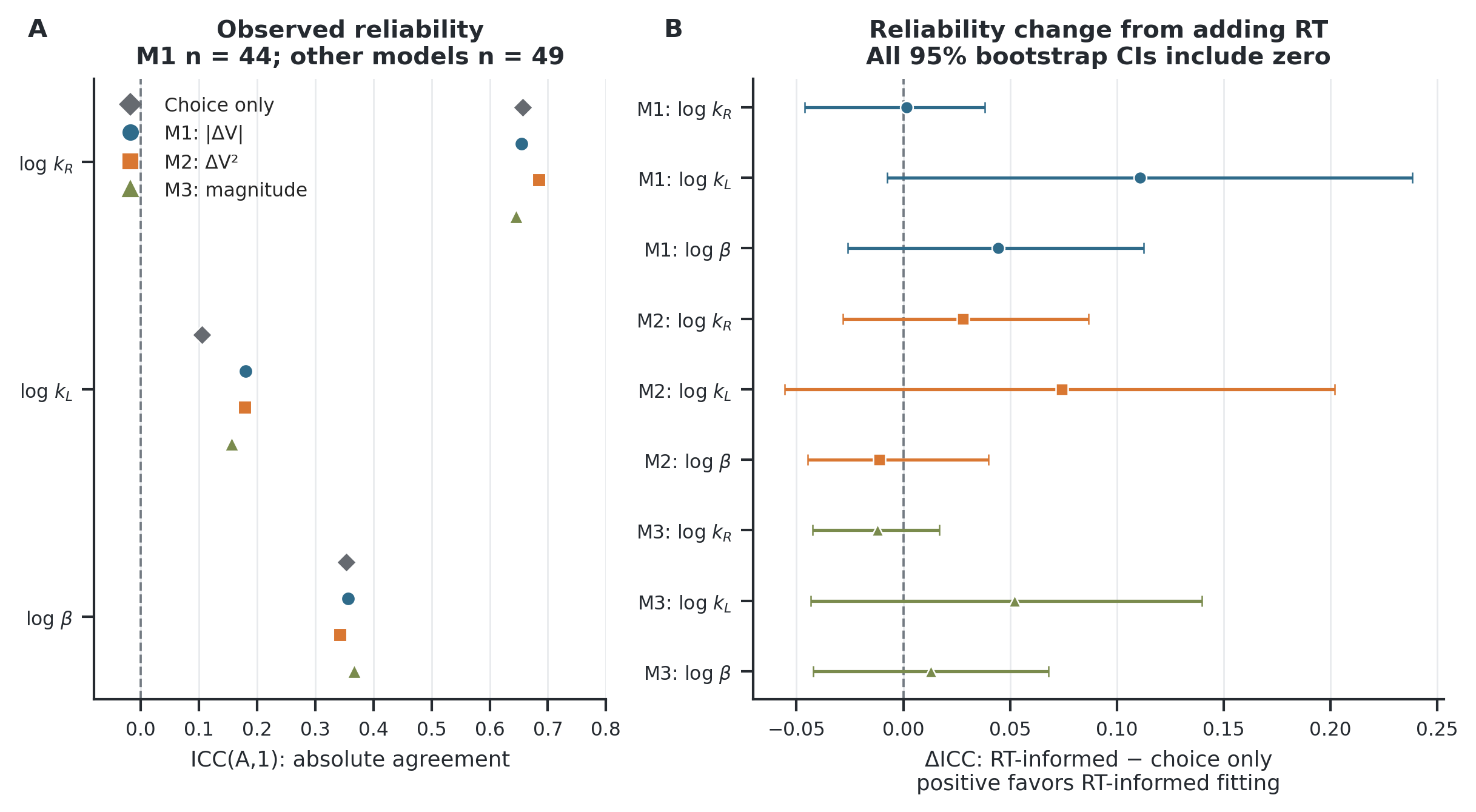}
\caption{
Across-run parameter agreement.
(A) ICC(A,1) from independently fitted Run-A and Run-B models under
the observed run-specific stimulus distributions. M1 uses 44 matched
participants; the remaining models use 49.
(B) Difference in shared-parameter ICC between each joint model
and the choice-only baseline.
Each contrast uses the same matched participants for both models.
Bars show unadjusted 95\% paired-participant percentile intervals,
all of which include zero.
}
\label{fig:reliability}
\end{figure}

Absolute-agreement ICCs for the joint models were
$0.645$--$0.685$ for reward discounting,
$0.157$--$0.181$ for loss discounting, and
$0.342$--$0.366$ for choice sensitivity
(Table~\ref{tab:reliability_full}).
Among the RT parameters, agreement was higher for baseline log RT and
residual variability than for the condition shift and RT slope;
ICCs for $\log b$ ranged from $-0.064$ to $0.090$. For changes in ICC
relative to the choice-only baseline, all intervals included zero
(Figure~\ref{fig:reliability}B).

Five independent M1 Run-B fits did not meet the additional
projected-gradient criterion, leaving 44 matched participants,
compared with 49 pairs for the other models. Interpreting this criterion
for M1 requires care because its absolute-value predictor is
non-differentiable at $\Delta V=0$. A large numerical gradient near
this point does not by itself establish optimization failure.
The exclusions applied only to M1 agreement estimates; Run-A-to-Run-B
prediction still included all 49 participants.

\begin{table}[tbp]
\centering
\small
\caption{Across-run parameter agreement.}
\label{tab:reliability_full}

\begin{threeparttable}

\begin{tabular*}{\textwidth}
{@{\extracolsep{\fill}}llrrr@{}}
\toprule
Model & Parameter & Matched $n$ & ICC(A,1) & Spearman $\rho$ \\
\midrule
Choice-only & $\log k_R$ & 49 & 0.657 & 0.787 \\
Choice-only & $\log k_L$ & 49 & 0.105 & 0.187 \\
Choice-only & $\log\beta$ & 49 & 0.354 & 0.645 \\
\midrule
M1 & $\log k_R$ & 44 & 0.654 & 0.763 \\
M1 & $\log k_L$ & 44 & 0.181 & 0.206 \\
M1 & $\log\beta$ & 44 & 0.357 & 0.609 \\
M1 & $\alpha$ & 44 & 0.719 & 0.689 \\
M1 & $\delta_L$ & 44 & 0.201 & 0.083 \\
M1 & $\log b$ & 44 & 0.051 & 0.128 \\
M1 & $\log\sigma$ & 44 & 0.573 & 0.602 \\
\midrule
M2 & $\log k_R$ & 49 & 0.685 & 0.793 \\
M2 & $\log k_L$ & 49 & 0.179 & 0.183 \\
M2 & $\log\beta$ & 49 & 0.342 & 0.632 \\
M2 & $\alpha$ & 49 & 0.686 & 0.702 \\
M2 & $\delta_L$ & 49 & 0.213 & 0.129 \\
M2 & $\log b$ & 49 & $-0.064$ & $-0.153$ \\
M2 & $\log\sigma$ & 49 & 0.620 & 0.636 \\
\midrule
M3 & $\log k_R$ & 49 & 0.645 & 0.787 \\
M3 & $\log k_L$ & 49 & 0.157 & 0.170 \\
M3 & $\log\beta$ & 49 & 0.366 & 0.615 \\
M3 & $\alpha$ & 49 & 0.695 & 0.691 \\
M3 & $\delta_L$ & 49 & 0.226 & 0.125 \\
M3 & $\log b$ & 49 & 0.090 & 0.156 \\
M3 & $\log\sigma$ & 49 & 0.618 & 0.633 \\
\bottomrule
\end{tabular*}

\begin{tablenotes}[flushleft]
\footnotesize
\item \textit{Note.}
ICC(A,1) measures single-measure absolute agreement, while Spearman
correlations summarize rank consistency. M1 uses 44 matched participants
because five independent Run-B fits failed the additional
projected-gradient criterion; the other rows use 49 participants.
Each joint-versus-choice-only ICC contrast uses the same matched sample
for both models. Its choice-only reference value may therefore differ
from the full-sample choice-only ICCs shown here.
\end{tablenotes}
\end{threeparttable}
\end{table}

\subsection{Held-out choice prediction}

For loss trials, the joint models yielded mean participant-level
choice MLPD values of $-0.689$ to $-0.661$, compared with $-0.680$ for
the choice-only baseline. Their accuracy ranged from $0.673$ to $0.682$.

Reward-trial means were much more extreme: choice MLPD ranged from
$-47.764$ to $-47.601$, compared with $-47.727$ for choice-only.
Accuracy nevertheless ranged from $0.639$ to $0.658$ across joint models,
with choice-only accuracy of $0.655$.
Full-sample medians of participant-level choice MLPD were approximately
$-0.66$ across models.

The divergence between log scores and accuracy reflects the penalty
for confidently incorrect predictions. One participant accounted for
much of the extreme reward means, with scores of approximately $-2291$
to $-2284$ across models. This participant's Run-A choice sensitivity
reached its upper bound in all four models ($\log\beta=4.60517$, or
$\beta\approx100$). All participants were retained in the primary
comparisons, but excluding this participant descriptively yielded mean
reward scores of approximately $-1.11$ to $-1.01$.

Joint-minus-choice-only MLPD differences ranged from
$-0.037$ to $0.125$ for reward trials and from
$-0.009$ to $0.019$ for loss trials
(Figure~\ref{fig:prediction}A).
Every unadjusted percentile interval included zero,
and all Holm-adjusted $p$ values were $1.000$.

\subsection{Held-out RT prediction}

Although participant medians were similar across models in both
conditions, extreme predictions strongly influenced the means
(Table~\ref{tab:fit_robustness}). For reward trials, M2's mean RT MLPD
was $-652.805$, with a lowest participant-level score of approximately
$-31{,}739$. Excluding that participant as a descriptive influence
check raised the mean to $-5.179$. The corresponding means after each
model's lowest-scoring participant was excluded were $-1.292$ for M1
and $-1.297$ for M3.

\begin{figure}[tbp]
\centering
\includegraphics[width=\linewidth]
{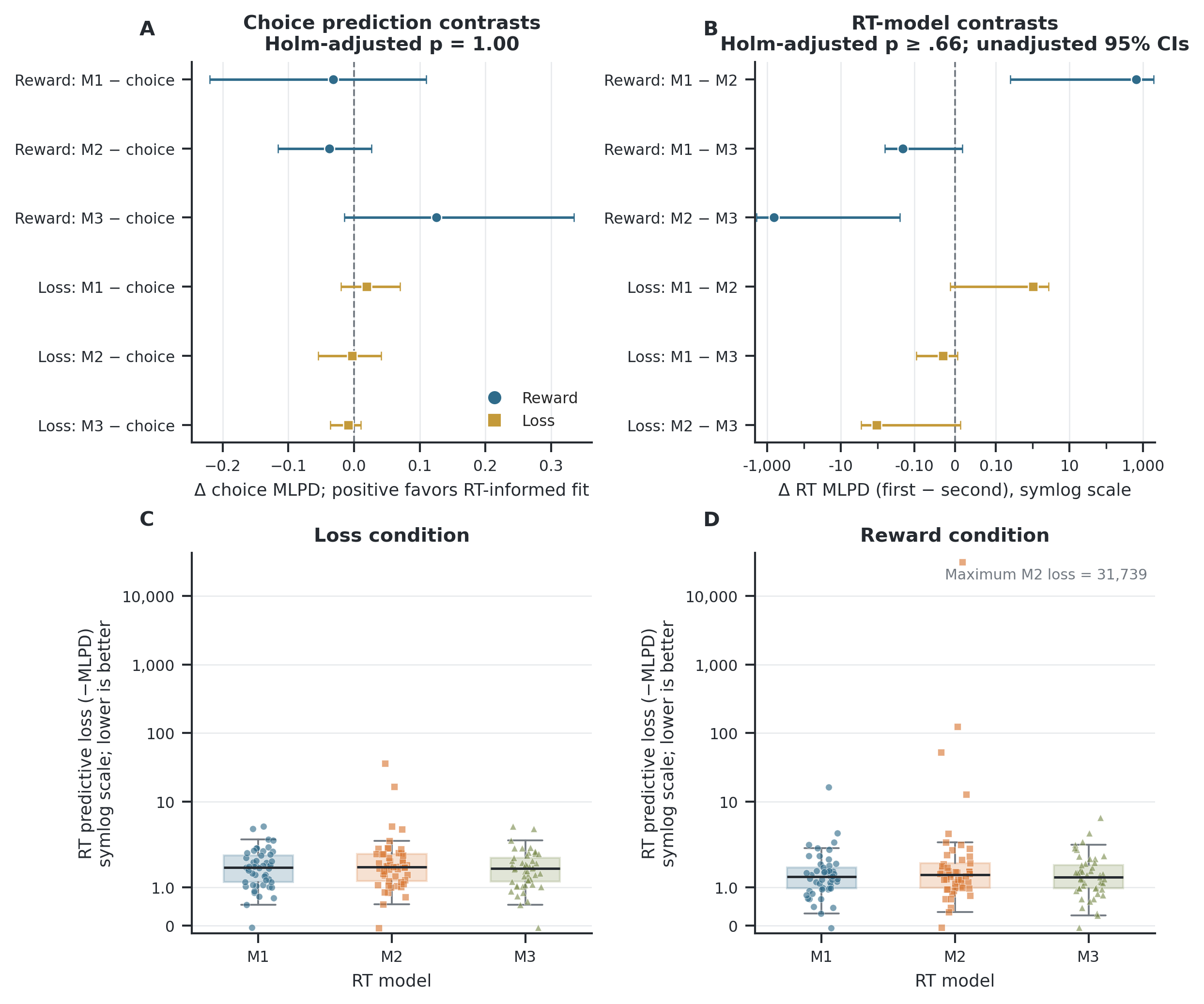}
\caption{
Held-out Run-B prediction using Run-A MAP estimates.
(A) Joint-model-minus-choice-only differences in choice MLPD.
(B) Pairwise differences in RT MLPD, expressed as the first model
minus the second.
Bars in A and B show unadjusted 95\% paired-participant percentile
intervals ($N=49$).
Holm correction was applied separately to the six choice contrasts
and six RT contrasts; no adjusted test was significant.
The centered-bootstrap tests are not inversions of the displayed
percentile intervals.
(C, D) Distributions of participant-level negative RT MLPD for loss
and reward trials, respectively, showing the influence of extreme
scores on the full-sample means. Lower values indicate better prediction.
}
\label{fig:prediction}
\end{figure}

\begin{samepage}
No pairwise RT-model test was significant after Holm correction
(minimum adjusted $p=0.660$, rounded;
Figure~\ref{fig:prediction}B).
For reward trials, the unadjusted percentile intervals for M1--M2 and
M2--M3 excluded zero, while their centered-bootstrap two-sided
$p$ values were approximately $0.110$ and $0.112$ before correction.
\par
\end{samepage}

\begin{table}[tbp]
\centering
\small
\caption{Fit diagnostics and sensitivity of held-out RT summaries.}
\label{tab:fit_robustness}

\begin{threeparttable}

\textit{A. Fit validity and boundary diagnostics}\par
\smallskip

\begin{tabularx}{\textwidth}
{@{}l*{3}{>{\centering\arraybackslash}X}@{}}
\toprule
Model
& \shortstack{Valid\\Run-A fits}
& \shortstack{Run-A fits\\near a boundary}
& \shortstack{Valid Run-B\\agreement fits} \\
\midrule
Choice-only & 49/49 & 1 & 49/49 \\
M1          & 49/49 & 1 & 44/49 \\
M2          & 49/49 & 1 & 49/49 \\
M3          & 49/49 & 1 & 49/49 \\
\bottomrule
\end{tabularx}

\medskip
\textit{B. Participant-level Run-B RT MLPD}\par
\smallskip

\setlength{\tabcolsep}{3pt}
\begin{tabularx}{\textwidth}
{@{}llr>{\raggedleft\arraybackslash}Xrr@{}}
\toprule
Model & Condition & Mean & Median [IQR] & Minimum
& \shortstack{Mean excluding\\minimum} \\
\midrule
M1 & Reward
& $-1.596$
& $-1.284$ [$-1.529,-0.977$]
& $-16.160$
& $-1.292$ \\

M1 & Loss
& $-1.575$
& $-1.527$ [$-1.849,-1.141$]
& $-4.333$
& $-1.518$ \\

M2 & Reward
& $-652.805$
& $-1.331$ [$-1.648,-0.992$]
& $-31{,}738.888$
& $-5.179$ \\

M2 & Loss
& $-2.588$
& $-1.543$ [$-1.880,-1.170$]
& $-36.416$
& $-1.883$ \\

M3 & Reward
& $-1.389$
& $-1.270$ [$-1.586,-0.981$]
& $-5.829$
& $-1.297$ \\

M3 & Loss
& $-1.546$
& $-1.507$ [$-1.783,-1.164$]
& $-4.379$
& $-1.487$ \\
\bottomrule
\end{tabularx}

\begin{tablenotes}[flushleft]
\footnotesize
\item \textit{Note.}
A boundary-near fit has at least one parameter within 1\% of its
optimization range. Independent Run-B agreement fits additionally
required a projected-gradient infinity norm $\leq10^{-3}$.
Panel B uses all 49 participants for each model and condition.
Scores are in nats per trial; larger values indicate better prediction.
The final column excludes the lowest-scoring participant separately
within each model--condition cell and is descriptive.
\end{tablenotes}
\end{threeparttable}
\end{table}

\subsection{Prediction under stimulus shift}

\begin{figure}[tbp]
\centering
\includegraphics[width=\linewidth]
{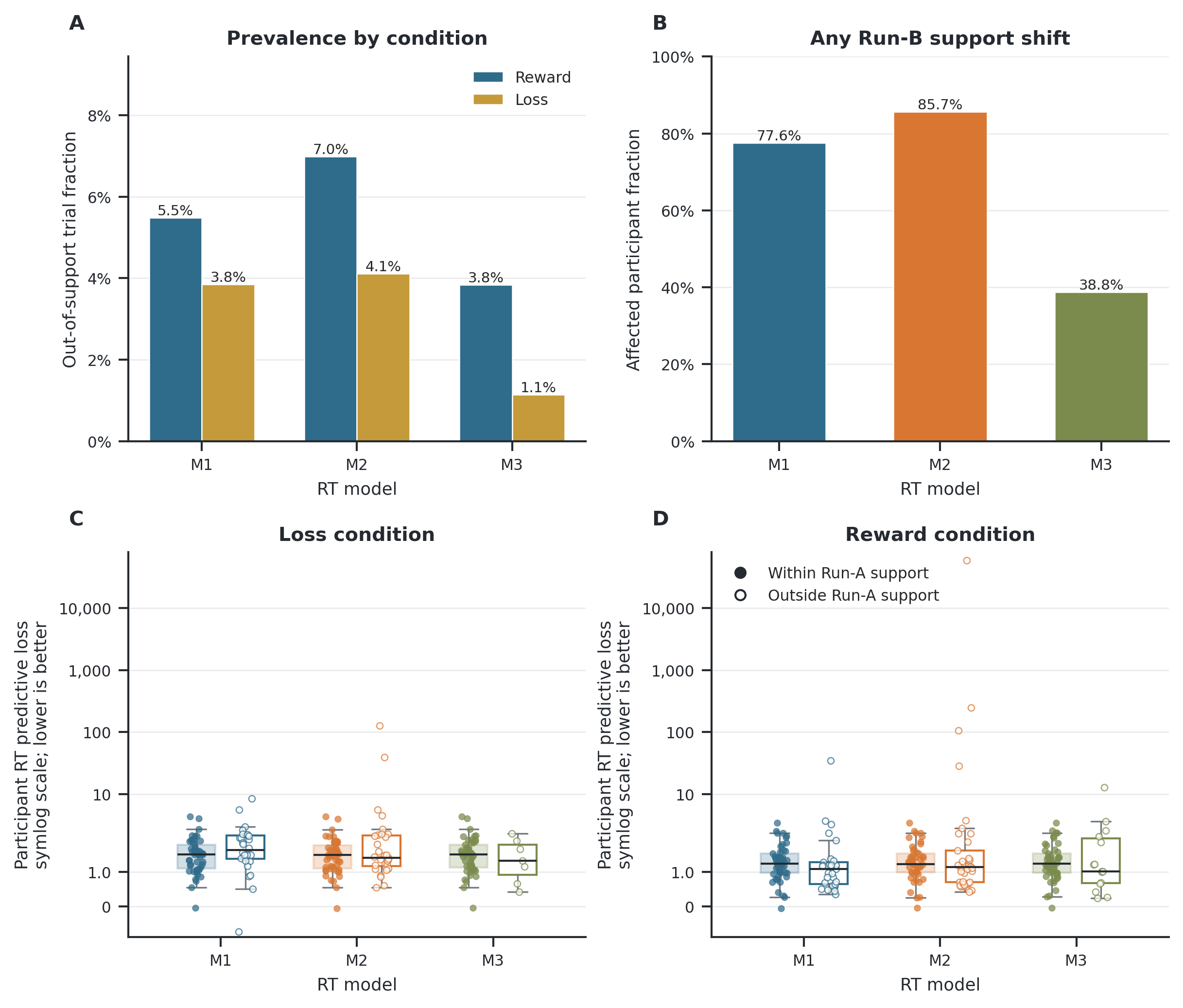}
\caption{
Fitted-predictor range shift and held-out RT prediction.
Run-B predictors were evaluated using Run-A parameter estimates.
A predictor was flagged when it fell outside the participant- and
model-specific minimum-to-maximum range across Run-A reward and loss
trials pooled together.
Condition-specific trial fractions use 4,894 retained reward trials
and 4,889 retained loss trials.
Affected-participant labels give the proportion with at least one
flagged trial in either condition.
Within-range predictive summaries are exploratory and involve
different trial subsets across models.
All observations were retained in the primary evaluation.
}
\label{fig:support-shift}
\end{figure}

Run-B reward predictors fell outside their participant-specific
Run-A fitted ranges on 5.5\% of trials for M1,
7.0\% for M2, and 3.8\% for M3.
The corresponding loss-trial proportions were
3.8\%, 4.1\%, and 1.1\%.
At least one out-of-range trial in either condition occurred in
38 of 49 participants for M1 (77.6\%),
42 for M2 (85.7\%), and
19 for M3 (38.8\%)
(Figure~\ref{fig:support-shift}).

Exploratory reward RT MLPD was approximately $-1.30$ on the different
trial subsets lying within each model's own fitted-predictor range.

\begin{samepage}
For fixed valuation parameters, $g_2=g_1^2$ is a monotonic transformation
of the nonnegative M1 predictor, so M1 and M2 would flag the same
out-of-range trials under a common valuation fit. Their observed
difference in flagged proportions reflects differences in fitted
valuation parameters. Squaring the predictor changes the influence
of extrapolated values on predicted log RT.
\par
\end{samepage}

Even when the fitted RT mapping matched the generating model, the
targeted stress simulations revealed extrapolation errors. For reward
trials, mean replicate-level RT MLPD within versus outside the fitted
range was approximately
$-0.705$ versus $-142.005$ for M1,
$-0.716$ versus $-542{,}904.176$ for M2, and
$-0.673$ versus $-90.364$ for M3.
For each model, within-range summaries averaged all 50 stress
replicates, whereas out-of-range summaries averaged the 42 replicates
containing qualifying trials.

\FloatBarrier
\section{Discussion}

Joint estimation yielded modest recovery gains for discounting rates
without clear improvements in empirical agreement or held-out choice
prediction. This contrast matters because recovery was evaluated under
generating distributions derived from the fitted models. The simulations
assess the estimator under those assumptions without independently
validating the inferred values. Calibration presented an additional
limitation: RT-slope estimates showed positive mean bias and calibration
slopes below one despite positive recovery correlations.

Several design and numerical factors complicate interpretation of the
higher agreement for reward than loss discounting. In Run B, faster RTs
and more uncertain choices coincided with different stimulus ranges
(Table~\ref{tab:data_summary}), so these behavioral changes cannot be
attributed uniquely to practice or valuation. The agreement comparison
was also affected by the additional fit-validity criterion applied only
to Run B. For M1,
the non-smooth predictor complicates the interpretation of gradient-based
exclusions.

The change in outcome amounts may also challenge the valuation function shared by
the choice and RT components. In a separate probability-discounting
study, reward magnitude affected discounting through an amount-dependent
exponent in a hyperboloid function \citep{myerson2011amount}. Our
simple hyperbolic specification fixes this exponent at one, with a
single discounting rate per participant and condition.

Held-out log scores revealed prediction failures that were less apparent
from accuracy or median scores. Confidently incorrect choice predictions
and severe RT errors had large effects on the means, making bootstrap inference
sensitive to influential participants. Under these conditions, the
non-significant adjusted tests do not establish equivalence among the
RT models. Although M3 avoided M2's most extreme empirical reward RT
failure, its lower flagged proportion was defined relative to a different
fitted-predictor range. The within-range scores also differed in the
trials contributing to each model.

The functional forms help explain the extrapolation errors. Without a
non-decision-time floor, all three mappings allow extreme predictor
values to drive predicted RT arbitrarily close to zero. M2 makes expected
log RT quadratic in value difference. With observed RT and other
parameters fixed, its leading log-density penalty can therefore grow
with the fourth power of that difference. The stress simulations probe
this mathematical sensitivity of the functions and estimators rather
than provide a controlled comparison of general predictive superiority.
They held generating parameters constant across runs, yet severe errors
occurred even when the fitted mapping matched the generating family.

Further evaluation should use matched stimulus distributions, common
trial subsets, and numerical diagnostics suited to each mapping. The
current evidence is limited by the sample of 49 participants, reuse of
source designs, and MAP plug-in prediction. Because the priors and
bounds differed across predictors, the comparisons concern complete
MAP specifications. The models also imposed negative RT associations
and conditional independence of choice and RT, while omitting lapse and
choice-bias components. Without a value-independent RT baseline, the
analysis could not determine whether subjective value improved
prediction beyond participant and condition effects.

\section*{Acknowledgments}

This study originated from the final project for Computational
Cognitive Science (Summer Term 2026) at Heidelberg University,
supervised by Prof.\ Dr.\ Georgia Koppe.
The probability-discounting dataset was provided for this project.

\section*{Data and code availability}

The analysis code, model configuration, saved analysis outputs,
and reproducibility instructions are available at
\href{https://github.com/bennh/probability-discounting-choice-rt}
{github.com/bennh/probability-discounting-choice-rt}.

\begingroup
\interlinepenalty=10000
\bibliographystyle{plainnat}
\bibliography{references}
\endgroup

\end{document}